\documentclass[trackchanges]{aastex702}

\usepackage{amsmath}

\DeclareMathOperator{\median}{median}
\accepted{to ApJL, December 2026}

\begin{document}

\title{Coronal Magnetic Field Measurements of Solar Flare Loops}

\author[orcid=0000-0001-9726-0738]{Ryan J. French}
\affiliation{Laboratory for Atmospheric and Space Physics, University of Colorado Boulder, 3665 Discovery Drive, Boulder, CO 80303, USA}

\email[show]{ryan.french@lasp.colorado.edu}

\author[orcid=0000-0002-3491-1983]{Alin R. Paraschiv} 
\affiliation{National Solar Observatory, 3665 Discovery Drive, Boulder, CO 80303, USA}
\email{arparaschiv@nso.edu}

\author[orcid=0000-0003-2102-0070]{Dana Longcope} 
\affiliation{Department of Physics, Montana State University, Bozeman, MT 59717, USA}
\email{longcope@montana.edu}

\author[orcid=0000-0001-8975-7605]{Maria D. Kazachenko}
\affiliation{National Solar Observatory, 3665 Discovery Drive, Boulder, CO 80303, USA}
\affiliation{Department of Astrophysical and Planetary Sciences, University of Colorado Boulder, 2000 Colorado Ave, Boulder, CO 80305, USA}
\affiliation{Laboratory for Atmospheric and Space Physics, University of Colorado Boulder, 3665 Discovery Drive, Boulder, CO 80303, USA}
\email{maria.kazachenko@colorado.edu}

\author[orcid=0000-0002-7451-9804]{Thomas A. Schad}
\affiliation{National Solar Observatory, 22 'Ōhi’a Kū Street, Makawao, HI 96768, USA.}
\email{tschad@nso.edu}

\author[orcid=0000-0002-8259-8303]{Lucas A. Tarr}
\affiliation{National Solar Observatory, 22 'Ōhi’a Kū Street, Makawao, HI 96768, USA.}
\email{ltarr@nso.edu}

\begin{abstract}

Solar flares are powered by the conversion of coronal magnetic energy into the acceleration of particles, heating of plasma, and emission across the electromagnetic spectrum. However, despite magnetism being the key driver of solar flare evolution, there are very few demonstrated techniques allowing the measurement of coronal magnetic fields in flares. In this work, we present observations of the decay phase of a long-duration X-class solar flare on 2025 March 28, using the U.S. National Science Foundation’s Daniel K. Inouye Solar Telescope (DKIST) Cryogenic Near-Infrared Spectropolarimeter (Cryo-NIRSP). We capture spectropolarimetric measurements of the coronal infrared Fe XIII 1074.7 and 1079.8 nm lines, and report the first measurements of Fe XIII circular polarization (Stokes \(V\)) from flare loops in both Fe XIII lines. At many locations in the flare looptops, the magnetic geometry allows us to assume that $B_{LOS} \approx B$, with magnetic field values of 10 to 45 G. We find our measurements and assumed magnetic field orientation to be consistent with a photospheric field extrapolation containing a current sheet.
\end{abstract}



\section{Introduction}
The evolution and reconfiguration of magnetic fields are the primary drivers of solar flares. However, due to long-standing observational challenges, direct imaging measurements of solar flare magnetic fields are rare and difficult to obtain. Previous coronal measurements of magnetic fields have been obtained through indirect radio and microwave imaging, such as those from the Expanded Owens Valley Solar Array \citep[EOVSA,][]{Gary2018}. These observations measure gyrosynchrotron emission from electrons gyrating along magnetic field lines \citep{Gary2023}, providing measurements of magnetic field strengths above the solar flare arcade \citep[e.g.][]{Fleishman2020} and in flare current sheets \citep{Chen2020}. However, indirect radio/microwave imaging capabilities are limited by currently available facilities, and can lack the suitable spatial resolution to probe the relationship between magnetic fields and plasma properties in the crucial flare loop regions. Further magnetic field diagnostics have been demonstrated by extreme ultraviolet (EUV) spectroscopy with the Hinode EUV Imaging Spectrometer \citep[EIS, ][]{Culhane2007}, leveraging magnetic-field-induced transition lines \citep{Landi2021}. This is a potentially powerful diagnostic, but flare datasets containing the required Fe lines are rare, and EIS sensor degradation brings large uncertainties in the measured magnetic field. Other indirect diagnostics for coronal flare magnetic fields come from static extrapolations  \citep[e.g.][]{Wiegelmann2012,He2023,Jarolim2023} or dynamical data-driven models (using magnetofrictional models, e.g., \citealt{Cheung2012,Lumme2022,Afanasyev+2023_ApJ}, or MHD simulations, e.g., \citealt{Fan2024,Schmieder2024}), which rely on photospheric vector magnetic field measurements as input.

Spectropolarimetric observations by the Coronal Multi-channel Polarimeter \citep[CoMP/UCoMP,][]{Tomczyk2008,Tomczyk2019} yield linear polarization (Stokes-Q/U) measurements of the Fe XIII 1074.7 nm line, which have offered insights into the coronal magnetic geometry and sub-pixel dynamics of flares \citep{French2019} -- but the limited aperture size of the instrument prevents measurement of the circular polarization (Stokes \(V\)) required to estimate magnetic field magnitude.
Circular polarization of the Fe XIII 1074.7 nm line was historically detected above non-flaring active regions using long integrations with earlier small-aperture coronagraphs \citep{Lin2000,Lin2004}.
More recently, coronal seismology has been proven viable for measuring coronal magnetic field projections \citep[e.g. ][]{Yang2020,yang2024}. New techniques that combine spectropolarimetric approaches with coronal seismology to infer coronal vector magnetic fields have been theoretically validated and applied to both CoMP and UCoMP observations \citep[i.e.][]{parsolo2026,paraschiv2026B}. Such methods have not yet been applied to study solar flares.

Recent advances in full-Stokes coronal spectropolarimetry and the 4-m aperture of the U.S. National Science Foundation's Daniel K. Inouye Solar Telescope \citep[DKIST,][]{Rimmele2020} now allow a new method of coronal magnetism diagnostics not previously possible. The DKIST Cryogenic Near Infrared Spectropolarimeter \citep[Cryo-NIRSP,][]{Fehlmann2023} has demonstrated capabilities of measuring coronal magnetic fields in a non-flaring active region, through observing Zeeman splitting in the Stokes \(I\)QUV profile of the Fe XIII 1074.7 nm coronal forbidden line \citep{Schad2024}.

In this letter, we report spectropolarimetric measurements of a solar flare by the DKIST/Cryo-NIRSP. We present the first spatially and temporally resolved magnetic field measurements of the post-reconnection flare arcade looptops of an X-class solar flare and compare our findings to model fields extrapolated from photospheric vector magnetograms.


\begin{figure}
    \centering
    \includegraphics[width=18cm]{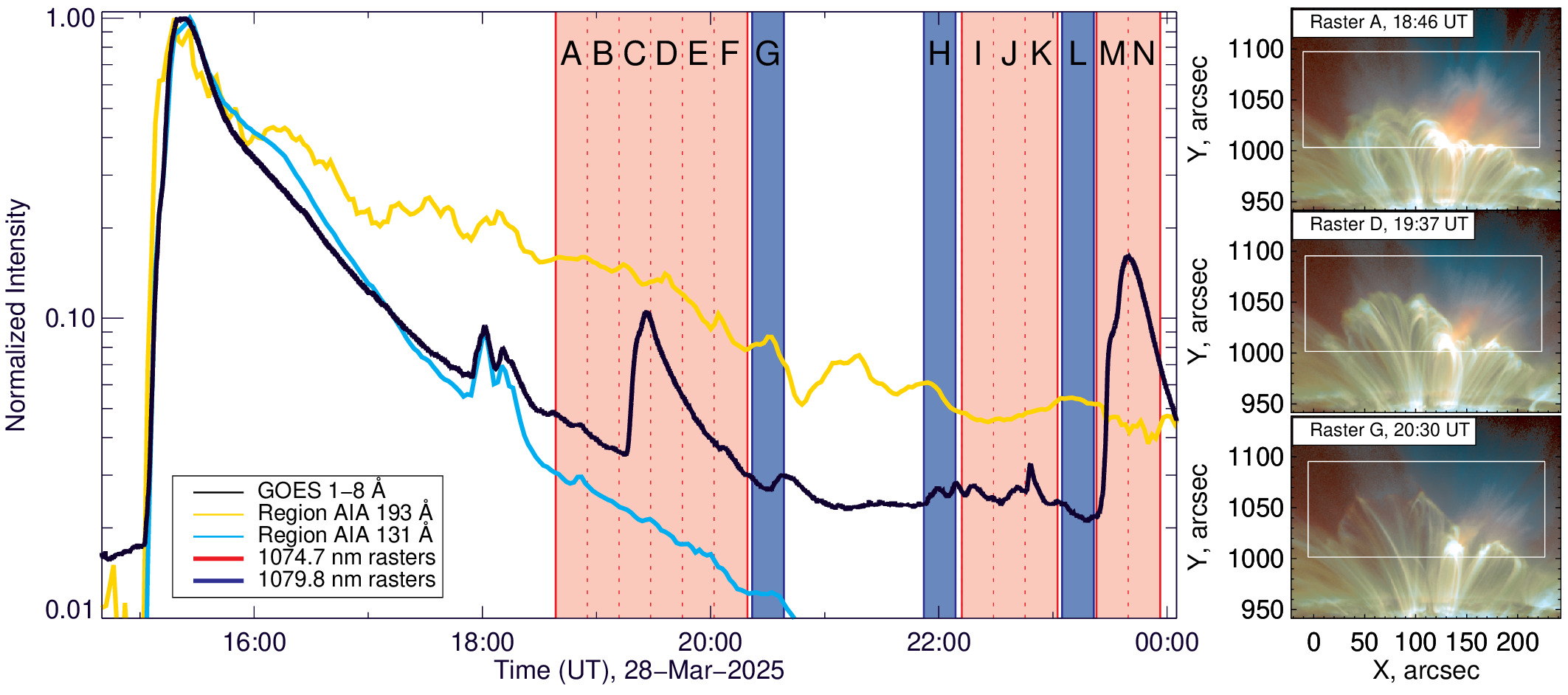}
    \caption{Left: DKIST/Cryo-NIRSP raster times, relative to the decaying X1.1-class solar flare. Lightcurves are normalized by their respective peak intensities. 1074.7 and 1079.8 nm rasters are shown in red and blue respectively, relative to GOES 1-8 Å emission and Fig 3 FOV lightcurves for AIA 193 and 131 Å emission. Rasters are labeled A-N, described in the corresponding Table \ref{tab:rasters}.
    Right: Composite images of AIA 131 \AA\ (cyan) and 171 \AA\ (red/yellow) emission, highlighting the Cryo-NIRSP FOV marked by the white box. Images are shown for median times of rasters A, D and G marked in the left panel. Images have been rotated out of their original coordinate system, to be parallel with the Cryo-NIRSP FOV on the east limb.}
    \label{fig:flare_timeline}
\end{figure}

\section{Observations}

\begin{table}
    \centering
    \begin{tabular}{ccccc}
        \textbf{Labels} & \textbf{Rasters} & \textbf{Wavelength} & \textbf{Time (UT)} & \textbf{Product/Dataset ID} \\
        A--F & 6 & Fe XIII 1074.7 nm & 18:38:32 -- 20:19:24 & L1-NLLJB/QKLBJQ \\
        G & 1 & Fe XIII 1079.8 nm & 20:21:54 -- 20:38:34 & L1-XUYPZ/UXVDYO\\
        H & 1 & Fe XIII 1079.8 nm & 21:52:07 -- 22:08:47 & L1-RVHOL/KUDZTD\\
        I--K & 3 & Fe XIII 1074.7 nm & 22:12:05 -- 23:02:26 & L1-UKKUY/EHSXQL \\
        L & 1 & Fe XIII 1079.8 nm & 23:04:50 -- 23:21:30 & L1-FCMQW/HLCZOY\\
        M--N & 2 & Fe XIII 1074.7 nm & 23:22:56 -- 23:56:26 & L1-KJIMT/AJPVGG\\
    \end{tabular}
    \caption{List of DKIST Cryo-NIRSP observations of the 2025 March 28 solar flare. The full observing sequence contains a series of 6 observations, each containing between 1-6 individual rasters. For each observation series the table presents the raster labels (shown in corresponding Figure \ref{fig:flare_timeline}), wavelength, number of rasters, observing time, and product/dataset IDs (\textit{Product/Dataset ID)}. The \textit{Product ID} can be used to persistently find the collected data in the DKIST Data Center. All observations fall under proposal \textit{PID\_3\_26}.}
    \label{tab:rasters}
\end{table}

Cryo-NIRSP is an infrared spectropolarimeter on the 4-m aperture DKIST. On 2025 March 28, DKIST/Cryo-NIRSP caught the decay phase of a long-duration X1.1-class solar flare over the east limb from AR 14046. Long-duration solar flares exhibit persistent soft X-ray emission in GOES lightcurves, with evidence that magnetic reconnection and energy release are ongoing in these events for many hours \citep[e.g.][]{French2020}. Figure \ref{fig:flare_timeline} presents the timing of Cryo-NIRSP rasters (labeled A-N) relative to the flare lightcurve. Observations begin over 3.5 hours after flare onset, yet flare emission is still significantly enhanced above background levels. The gold and cyan curves show emission from the flaring active region in the 193 \AA\ and 131 \AA\ channels of the Solar Dynamics Observatory / Atmospheric Imaging Assembly \citep[SDO/AIA;][]{Lemen2012}. The 193 \AA\ emission is primarily sensitive to Fe XII plasma (at 1.6 MK), with a weaker contribution from hotter Fe XXIV (20 MK). 131 \AA\ emission observes hotter flaring Fe XXI plasma at 10 MK (with a cooler contribution from Fe VIII). The black curve shows full-disk 1-8 \AA\ soft X-ray emission from the GOES X-ray Sensor, classifying the flare as an X1.1-class event. Additional spikes in the GOES lightcurve, which are not visible in the AIA lightcurves, are from other regions on the Sun. 

\begin{figure}
    \centering
    \includegraphics[width=1\linewidth]{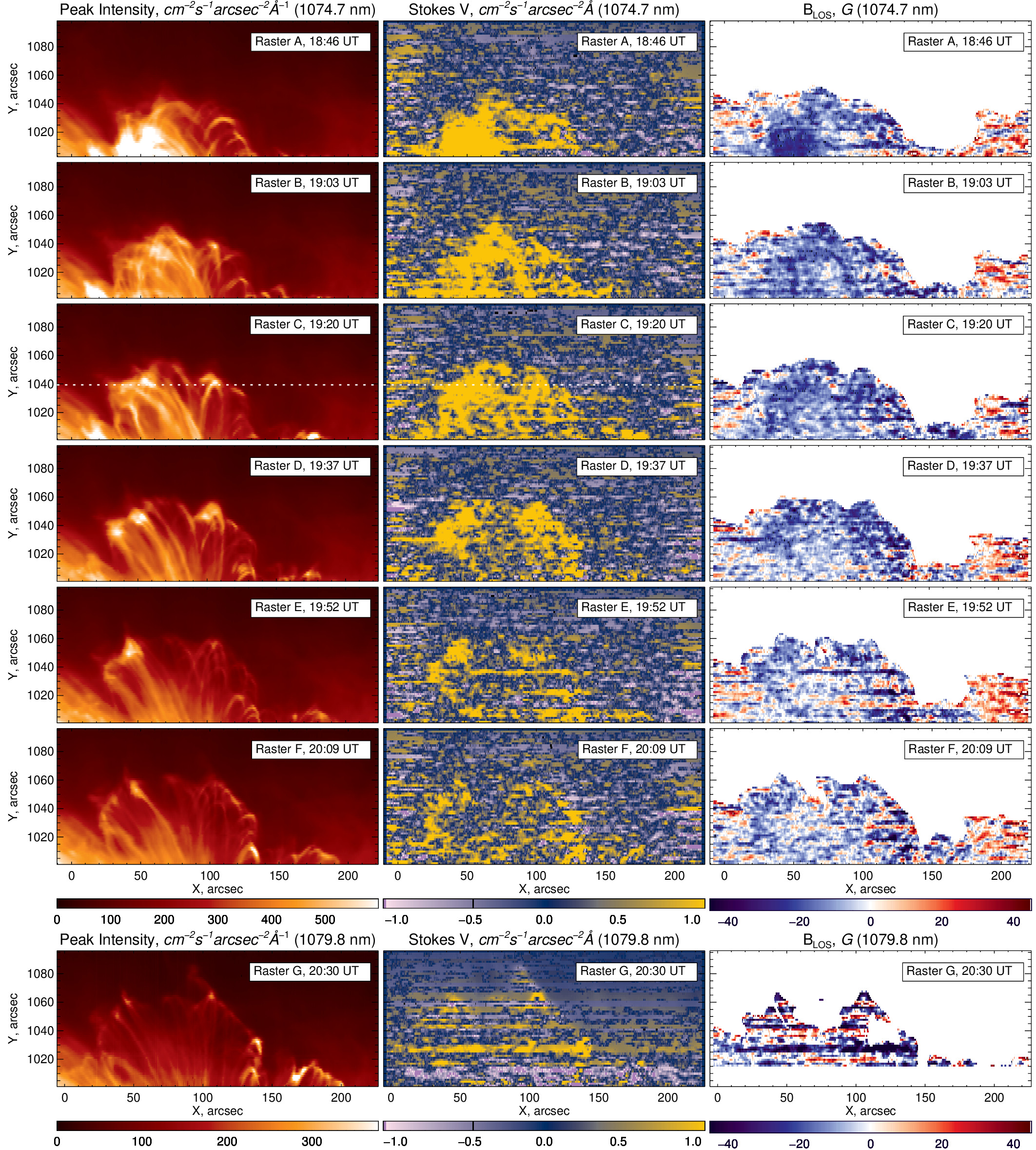}
    \caption{Left: Peak intensity amplitude ($photons\, cm^{-2}\, s^{-1}\, arcsec^{-2}\, \text{\textit{\AA}}^{-1}$) of the Fe XIII 1074.7 (A-F) and 1079.8 nm (G) rasters. Middle: profile-normalized Stokes \(V\)($photons\, cm^{-2}\, s^{-1}\, arcsec^{-2}\, \text{\textit{\AA}}$) maps for the same intensity maps displayed in the left column. Right: $B_{LOS}$ maps (masked) for each raster. The horizontal dashed white line in Raster C marks the location of the sample Stokes profile cross-section presented in Figure \ref{fig:stokes_all}.}
    \label{fig:StokesIV}
\end{figure}

The timing and wavelength details of each Cryo-NIRSP raster are provided in Table \ref{tab:rasters}, including \textit{Product ID} and \textit{Dataset ID} numbers needed to access the original data from the DKIST Data Center. All data were collected as a part of proposal \textit{PID\_3\_26}. In this work, we focus on rasters A-G -- a sequence of six Fe XIII 1074.7 nm rasters and one Fe XIII 1079.8 nm raster, centered at helioprojective coordinates $(X,Y) \approx (-1052\arcsec,\,105\arcsec)$. For each raster, full spectropolarimetric measurements of Stokes \(I\) (intensity), Stokes \(Q/U\) (linear polarization) and Stokes \(V\) (circular polarization) are captured. The right column of Figure \ref{fig:flare_timeline} presents a composite blend of SDO/AIA 171 \AA\ (red/yellow) and 131 \AA\ (cyan) images, highlighting the Cryo-NIRSP field-of-view (FOV) relative to the solar flare arcade loops and supra-arcade fan region \citep[e.g.][]{McKenzie1999} -- for the median time of example rasters A, D \& G. The FOV reveals that Cryo-NIRSP is centered on the bright EUV looptops in AIA images, high above the solar limb. The solar flare loops are present above the eastern limb, but the AIA images are rotated (by an angle of 84$^\circ$) into a coordinate system parallel and perpendicular to the Cryo-NIRSP slit and step position, respectively.

The first column of Figure \ref{fig:StokesIV} presents the peak intensity amplitude of the Fe XIII 1074.7 nm (A-F) and 1079.8 nm (G) rasters. For each raster, the Cryo-NIRSP slit is positioned horizontally, rastering from the bottom to top of the image with 68 slit steps of 1.5\arcsec (and two repeats per slit step) to provide a raster duration of 16 minutes and 41 seconds. Along the slit, there is an instrument sampling pixel size of $\sim0.12$\arcsec. True instrument resolution is dependent on atmospheric conditions and coronal brightness. Before fitting the data, we apply binning along the slit to improve the signal-to-noise of the measurement -- described in the next section.

\section{Coronal Magnetic Field Measurements}\label{sec:measurements}


To infer the line-of-sight magnetic field ($B_{LOS}$) in the flare loops, we must isolate and fit the Stokes \(V\) parameter. This analysis follows the public Cryo-NIRSP data processing and spectral fitting approaches\footnote[1]{\href{https://bitbucket.org/dkist-community-code/cryonirsp-notebooks/src/main/first\_release\_specFitting/}{Cryo-NIRSP Tutorial for Spectropolarimetric Line Fitting}}, customized for this specific dataset.
We outline these steps below.
We begin by fitting the spectroscopic data. For each pixel in the raster, we assign a helioprojective coordinate and fit the intensity (Stokes \(I\)) across the full spectral window using a solar and telluric spectral atlas, which allow us to isolate the coronal spectra from telluric absorption and photospheric light scattered into the line-of-sight by atmospheric and instrumental effects \citep{Ali_2022, Schad2024, Schad_2024_SiX}. We identify a linear trend along the spectral window, which we fit and remove in order to fit individual spectral line intensities. To improve signal-to-noise, we take the mean of the two repeats at each slit step, whilst taking a 3-pixel rolling average along the slit. The peak intensity amplitude of the Fe XIII 1074.7 nm (or 1079.8 nm) line rasters are presented in the first column of Figure \ref{fig:StokesIV}.
We fit the intensity profile of the Fe XIII lines (in separate rasters), trialing both single and double-Gaussian fits of data. We find the double-Gaussian fit yields better results in the lower flare arcade, capturing multiple loop components in the line-of-sight (LOS). However, the single-Gaussian fit adequately captures the arcade looptops of interest for this study.  

Following a successful spectroscopic fit (Stokes \(I\)), we next fit the entire spectropolarimetric (Stokes \(I\)QUV) dataset. We repeat the steps listed in the previous paragraph for the Stokes-QUV measurements, enacting a wider 40-pixel rolling binning-average along the slit direction to improve the signal-to-noise of the Stokes \(V\) detection. This 40-pixel window was chosen to balance signal-to-noise (experimenting with this window changed the Stokes \(V\) detection significance, but did not significantly alter measured values). The resulting raster therefore has a 4.8\arcsec\ resolution along the slit, whilst retaining the original 1.5\arcsec\ step size perpendicular to the slit. We fit the binned spectropolarimetric data for the relevant Fe XIII 1074.7 nm or 1079.8 nm line in each raster, again finding a single-Gaussian fit suitable for the flare looptop region. 
These fitting steps evaluate and remove cross-talk in order to recover a clear Stokes \(V\) signal of a presumed antisymmetric profile shape in locations where the observations permit. 
Further information about the methodology of cross-talk reduction implemented in this study can be found in the supplementary material of \citet{Schad2024}.

Figure \ref{fig:stokes_all} in Appendix \ref{sec:appendix_spectra} shows an example of cross-talk corrected Stokes \(IQUV\) data at the slit position marked by the white dashed line in Raster C of Figure \ref{fig:StokesIV}. The spectra show strong signals through the flare loops, with a weaker Stokes \(I\) signal (and no clear Stokes \(V\) signal) in the ambient corona. We calculate a profile-normalized Stokes \(V\) for each pixel (see Appendix \ref{sec:appendix_stokesv}). 
We present maps of this Stokes \(V\) quantity in the middle column of Figure \ref{fig:StokesIV} for each raster scan. Included in the bottom row of Figure \ref{fig:StokesIV} is a Stokes \(V\) map for the Fe XIII 1079.8 nm line. 
To our knowledge, this is the first clear detection of Zeeman-induced circular polarization in the typically weaker line of the Fe XIII pair.

\begin{figure}
    \centering
    \includegraphics[width=1\linewidth]{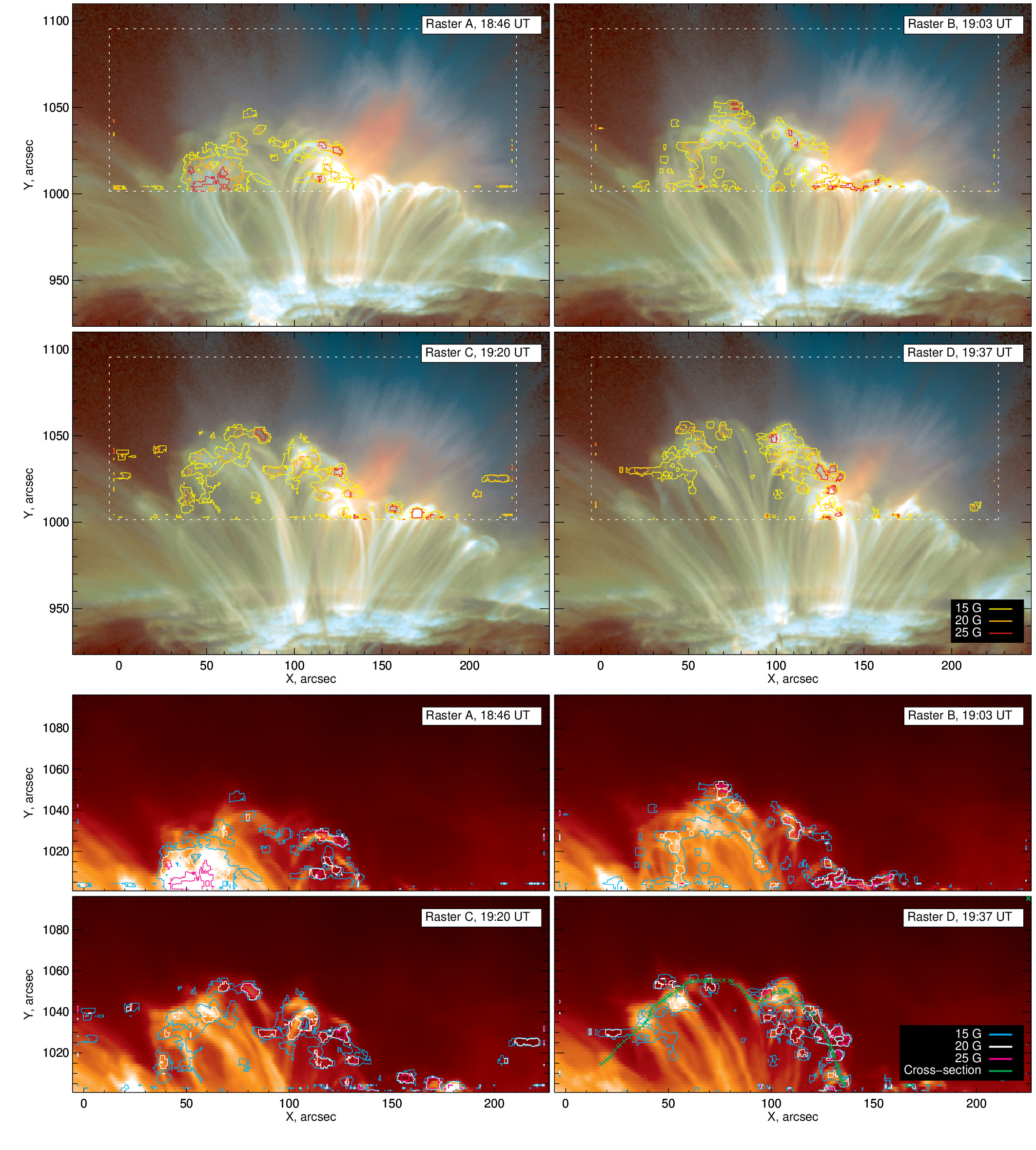}
    \caption{Contours of $|{B_{LOS}}|$ within the flare loop arcade for rasters A-D. The contours are overlaid on: Top: composite images of SDO/AIA 131 \AA\ (cyan) and 171 \AA\ (red/yellow) data. The white box denotes the Cryo-NIRSP FOV.
    Bottom: Cryo-NIRSP Fe XIII 1074.7 nm Stokes \(I\) maps ($photons\, cm^{-2}\, s^{-1}\, arcsec^{-2}$). The green points marked in Raster D (bottom) mark the magnetic field locations plotted in Figure \ref{fig:extrapolation}.}
    \label{fig:AIA_B}
\end{figure}

Using the weak-field Zeeman approximation \citep[see][for a coronal formalism derivation]{judge1998,Casini+Judge1999}, we calculate $B_{LOS}$ from the Stokes \(V\) values of each pixel. 
For our analytical approximations of the $B_{LOS}$ field magnitudes, we adopt effective Land\'e factors of 1.5 and 1.44 for the Fe XIII 1074.7 and 1079.8 nm lines, respectively. These values are calculated from the level Land\'e factors discussed by \citet{Schiffmann2021}, using the transition formula for the effective Land\'e factor.
To enhance significance of the $B_{LOS}$ values, we apply a mask to each raster, retaining only pixels with Stokes \(I\) and Stokes \(V\) values exceeding conservative threshold values. The thresholds were selected manually for each Fe XIII line to retain visually coherent structures in the Stokes $I$ and profile-normalized Stokes $V$ maps. For the 1074.7 and 1079.8 nm lines, respectively, we require peak Stokes $I$ intensities exceeding 165 and 100 photons cm$^{-2}$ s$^{-1}$ arcsec$^{-2}$ Å$^{-1}$, and absolute profile-normalized Stokes $V$ coefficients exceeding 0.34 and 0.27 photons cm$^{-2}$ s$^{-1}$ arcsec$^{-2}$ Å. These strict thresholds create a conservative mask, as the intensity threshold removes most background pixels outside of the arcade structure, and the Stokes $V$ threshold removes pixels with a Stokes $V$ signal below the measured background noise (see Appendix \ref{sec:appendix_spectra}).
The mask-applied $B_{LOS}$ map is presented in the right column of Figure \ref{fig:StokesIV}. The maps are cleaned up by removing individual pixels of data surrounded by null values from the mask.
Blue values highlight negative $B_{LOS}$ values, and red positive. 

To better compare the location of strong $B_{LOS}$ values relative to the flare loops, Figure \ref{fig:AIA_B} displays $|B_{LOS}|$ contours of 15, 20 and 25 G overlaid on composite AIA images (top panels) and Cryo-NIRSP Fe XIII 1074.7 nm Stokes \(I\) maps.
We find strong $B_{LOS}$ values at the looptops of the flare arcade, with contours clearly tracing the full magnetic loop structure (e.g. raster B). Due to the magnetic orientation of the flare loop arcade over the solar limb, the apexes of many of the flare looptops appear closely aligned with the Earth-Sun line. This alignment suggests that $B_{LOS}\approx B$ for these select looptop locations -- providing a measurement of $B$ at the solar flare looptops. The accuracy of this assumption is discussed in the following section.

\section{Comparison to Flare Magnetic Modeling}

We compare our measured magnetic field values at the flare looptop with results from photospheric extrapolations. Specifically, we utilize the Eruptive Schatten Current Sheet extrapolation \citep[ESCS,][]{Longcope2026b}, which extrapolates a magnetogram into a three-dimensional equilibrium containing non-planar current sheets, generalizing the most prevalent model for the flaring magnetic field with a straight, vertical current sheet terminating in a Y-type null.
The extrapolation uses SHARP vector magnetograms \citep{Bobra2014} from the SDO Helioseismic and Magnetic Imager \citep[HMI, ][]{Schou2012}. To reduce projection effects at the limb, we use the SHARP radial magnetic field from 16 hours later (12:00 UT 29 Mar. 2025) to produce a magnetic model.  The magnetogram's $0.03^{\circ}$ ($0.36$ Mm) pixels were down-sampled to $1.1$ Mm within a $290\,{\rm Mm}\times 130\,{\rm Mm}$ rectangular region. To mitigate boundary effects, this region was placed at the center of a larger region by padding with zeros for $163$ Mm out to conducting lateral boundaries on all four sides.  The radial field is used as the vertical field component along the lower boundary, $z=0$, for an ESCS extrapolation with a specified opening height of $z_{\rm op}=124$ Mm. 

\begin{figure}
    \centering
    \includegraphics[width=15cm]{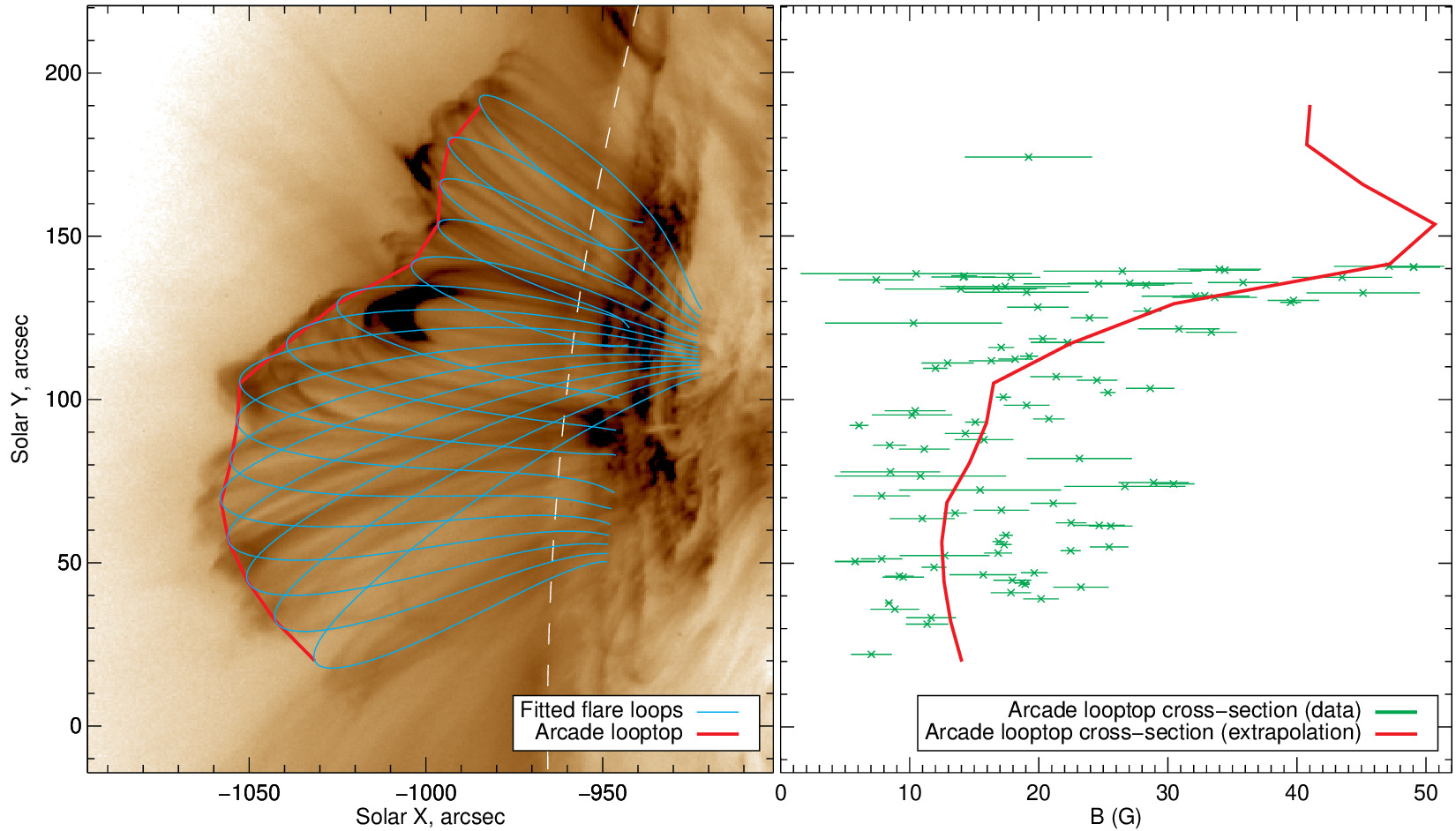}
    \caption{Left: The background image shows a 19:37 UT AIA 193 \AA\ image, in its original orientation (no rotation). The cyan lines show the positions of the fitted looptops from the photospheric extrapolation, with the red line marking the flare looptop.
    Right: Red line marks the modeled $B$ values obtained at the top of the extrapolated flare loop positions (marked in left panel). The green data points plot the mean measured $B_{LOS}$ values (where we assume $B_{LOS} \approx B$) of loop-top pixel clusters, the locations of which are shown in Figure \ref{fig:AIA_B}. Error bars show the standard deviation of measured $B_{LOS}$ values in each pixel-cluster, capturing spatial variability and measurement uncertainty.}
    \label{fig:extrapolation}
\end{figure}

The left panel of Figure \ref{fig:extrapolation} displays closed field lines from the extrapolation (cyan lines), traced from the flare loop apexes visible in the cotemporal inverted 193 \AA\ AIA image at 19:37 UT (median time of raster D). Above the closed field lines is an extrapolated high altitude current sheet, not shown in the figure.
The apex of the fitted flare arcade is highlighted in red, the magnetic field along which is plotted (also in red) in the corresponding right panel. The magnitude of the magnetic field, $B$, varies with altitude along the top of the arcade (plotted against \textit{Solar Y}), ranging from 12--50 G. We compare these magnetic field values, obtained from photospheric extrapolations, with the measured $B_{LOS}$ ($\approx B$) values obtained from the Cryo-NIRSP measurements. The green data points in the bottom-right panel of Figure \ref{fig:AIA_B} mark a cross-section along the apex of the observed flare loops. These data points were selected manually to trace the visible loops, so differ slightly from the fixed apex of the extrapolated field loops (Figure \ref{fig:extrapolation}). The $B_{LOS}$ values along this cross-section are plotted in green in Figure \ref{fig:extrapolation}, for ease of comparison against the extrapolated measurements. The Cryo-NIRSP FOV is close to perpendicular (84$^\circ$) to the AIA data, so \textit{Solar Y} in Figure \ref{fig:extrapolation} closely corresponds to \textit{X} in the Cryo-NIRSP figures. For each pixel in the cross-section along the looptop apex, the corresponding $B_{LOS}$ value marks the mean of a range of 10 pixels (along the slit) either side of the selected pixel, and error bars calculated as the standard deviation of the pixels in this range. These error bars therefore capture spatial variability in addition to measurement uncertainty.
The Cryo-NIRSP data reveal $B_{LOS}$ values ranging from $\approx 10-45$ G, tracing a similar correlation along the arcade to the extrapolated values, although the lower-altitude loops with \textit{Solar-Y} $>140^{\arcsec}$ lay outside Cyro-NIRSP FOV, whose inner boundary is at \textit{Solar-X}$\approx -1000$.

In the extrapolation, the top of the flare loops are orientated 12--30$^\circ$ out of the LOS. At these angles, $B_{LOS}$ will differ from $B$ by 2--13\%, beginning to justify the assumption in our Cryo-NIRSP measurements that $B_{LOS} \approx B$. 
However, the extrapolation relies on photospheric magnetic field measurements from 16 hours after the flare, so may be outdated. We therefore conduct a simple analysis of EUV flare loop geometry to further justify the $B_{LOS} \approx B$ approximation. Assuming a semi-circular loop shape \citep[see][for discussion on this assumption]{Reale2014,Reep2022}, comparing loop height ($h$) with apparent footpoint separation ($d_{app}$) in AIA 193 \AA\ images will provide an estimate for the loop LOS angle through $\theta =\sin^{-1} d_{app}/2h$. Investigating ten representative flare loops at 19:37 UT (the same time as raster D examined in Figure \ref{fig:AIA_B}), we find the majority of loops deviate $<15^\circ$ from the LOS, justifying our $B_{LOS} \approx B$ approximation.

\section{Discussion and Conclusion}

In this letter, we have demonstrated a new diagnostic capability for measuring the magnetic field of solar flare loops. Using the DKIST/Cryo-NIRSP instrument, we have presented the first Stokes \(V\) measurements of Fe XIII 1074.7 nm in a solar flare, and the first Stokes \(V\) measurements of Fe XIII 1079.8 nm in the solar corona. Using the weak-field approximation, the Stokes \(V\) measurements allow us to infer $B_{LOS}$, for which we have demonstrated that $B_{LOS}\approx B$ along much of the apex of the flare loop arcade (where the orientation of the flare loops lay close to the LOS). We find Fe XIII 1074.7 nm magnetic field values in the range of 10--45 G. Although we do not investigate the Fe XIII 1079.8 nm $B_{LOS}$ values (included in Figure \ref{fig:StokesIV}) in any detail, we note that the maps are significantly noisier than the 1074.7 nm line. Despite this, $B_{LOS}$ values between raster F (1074.7 nm) and G (1079.8 nm) do correlate closely at the bright looptops (e.g. at $X=140''$, $Y=1035''$), remaining by this point in the flare decay.

Our measured flare loop $B_{LOS}$ values (of 10--45 G at $\approx$30--70 Mm above the limb) are in line with, but slightly higher than, the $B_{LOS}\approx15$ G values measured in non-flaring Fe XIII active region loops by \citet{Schad2024}. 
We note that although our observations occur 3.5 hours into the decay phase of the flare, the X1.1-class flare is a long-duration event -- still displaying clear signatures of ongoing energy release long beyond the Cryo-NIRSP observations analyzed in this study. We find these values to be notably lower than the 350 G at 25 Mm values reported in post-flare loops by \citet{Kuridze2019}, who measured the cooler chromospheric Ca II 854.2 nm line. Although their field values far exceed ours, they are capturing a different plasma regime (chromospheric versus coronal plasma), only $<1$ hour into a long-duration X11.8-class\footnote[2]{\label{fn:GOES}GOES flare classes were recalibrated by NOAA in May 2020, where previous flare classes had been underreported by a factor of 0.7. The September 10th 2017 flare is therefore an X11.8-class event, although reported at the time as an X8.2 level. For more information, see \url{https://data.ngdc.noaa.gov/platforms/solar-space-observing-satellites/goes/goes16/l2/docs/GOES-R_XRS_L2_Data_Users_Guide.pdf}} solar flare on September 10th 2017. 
\citet{Fleishman2020} find magnetic field strengths in the 200-300G range based on radio observations from EOVSA for the same September 10th 2017 event, which were also comparable to model fields extrapolated from photospheric magnetograms.  The difference compared to our observations may again be explained in part by the different plasma populations measured by each technique, with microwave studies capturing the field strength present at the site of accelerated electrons above the looptop region, and Fe XIII spectropolarimetry measuring post-reconnection loops with temperatures of 1.6 MK. Other factors are also at play, including notably the phase of the flare (impulsive versus gradual/decay), flare magnitude, and active region size (the 2017 event came from an active region roughly an order of magnitude larger than the one studied here). 
We lack the Cryo-NIRSP coverage from our event to determine whether $B$ values would have been significantly higher than our recorded 10--45 G earlier, during the impulsive phase of the flare.
Future Cryo-NIRSP observations of the impulsive phase of a solar flare are needed to investigate how flare loop $B$ values evolve across the full flare duration. 
Similarly, future coordinated magnetic field observations between Cryo-NIRSP (measuring coronal flare loops), other ground-based facilities (which may capture chromospheric flare loops) and radio/microwave facilities (measuring accelerated electrons in higher energy plasma), offer the possibility of shedding light on the disparity in measured magnetic field among these different observational methods and plasma regimes.

The results presented in this letter, showcasing the Cryo-NIRSP $B_{LOS}$ measurement, demonstrate the rich potential of Cryo-NIRSP for future flare studies. The observing proposal for which these data were collected (\textit{PID\_3\_26}), was not optimized to measure Stokes \(V\), but was instead designed to measure the often stronger linear polarization signal (to be explored in future work). As such, each raster step included only 2 modulation repeats, instead of greater repeat numbers needed to measure Stokes \(V\) in the active region corona. However, due to the X1.1-class solar flare, the Fe XIII flare loops were so bright, even several hours after flare onset, that the Stokes \(V\) signal was clearly discernible (Figure \ref{fig:stokes_all}). Future Cryo-NIRSP observing programs could be better optimized for flare campaigns, perhaps by rotating the rastering slit radial to the limb, with fewer and sparser raster steps, to improve the cadence of the repeating rasters considerably to $\lessapprox2$ minutes. The two Fe XIII lines form a density-sensitive pair, which we have not yet fully utilized due to significant evolution of the flare loops between successive rasters, $\gtrsim 16$ min. In future (higher-cadence) observations of solar flares from Cryo-NIRSP, magnetic field and density diagnostics could be combined to measure the spatial and temporal evolution of Alfv\'en velocity and plasma beta in flare loops, comparing these values directly to resolved plasma properties (e.g. Doppler velocity and line width).

\appendix

\section{Sample spectra}
\label{sec:appendix_spectra}

\begin{figure}
    \centering
    \includegraphics[width=1\linewidth]{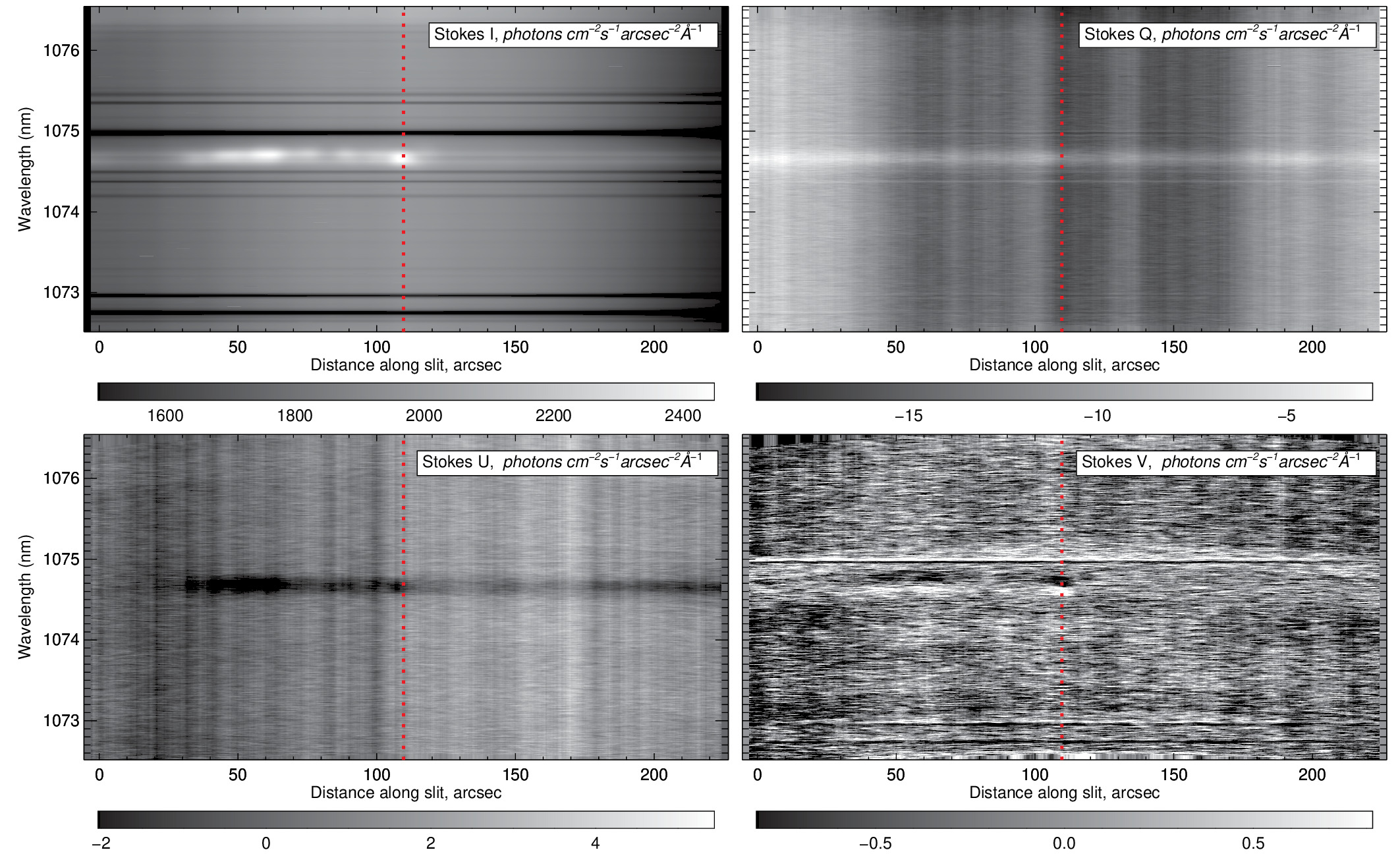}
    \caption{Profiles of Stokes \(IQUV\) along the Cryo-NIRSP slit for the horizontal slice highlighted in Raster C of Figure \ref{fig:StokesIV}. The vertical red line shows the location of the spectral profiles displayed in Figure \ref{fig:crosstalk}.}
    \label{fig:stokes_all}
\end{figure}

Figure \ref{fig:stokes_all} displays a sample spectropolarimetric observation of all four Stokes parameters for the Fe XIII 1074.7 nm line, for the horizontal slice in Raster C highlighted in Figure \ref{fig:StokesIV}. The Fe XIII line is visible as a clear bright signature in the Stokes \(I\) plot, with varying brightness levels caused by the spectrograph slit intersecting bright flare loops. The darker lines are a mixture of photospheric absorption lines (scattered into the line-of-sight by the terrestrial atmosphere and/or the telescope optics) and telluric absorption lines \citep[see, e.g.,][]{Ali_2022}. Cospatially-located with the bright intensity emission is a clear Stokes \(V\) signal, marked by the inverted black/white signal characteristic of an antisymmetric Stokes \(V\) profile. Stokes \(V\) signatures are also detected in the photospheric absorption lines present in the atmospheric and instrumental stray-light spectrum. Residual cross-talk from Stokes $I$, $Q$, and $U$ into Stokes $V$ was quantified and corrected during the spectral fitting procedure.

\begin{figure}
    \centering
    \includegraphics[width=1\linewidth]{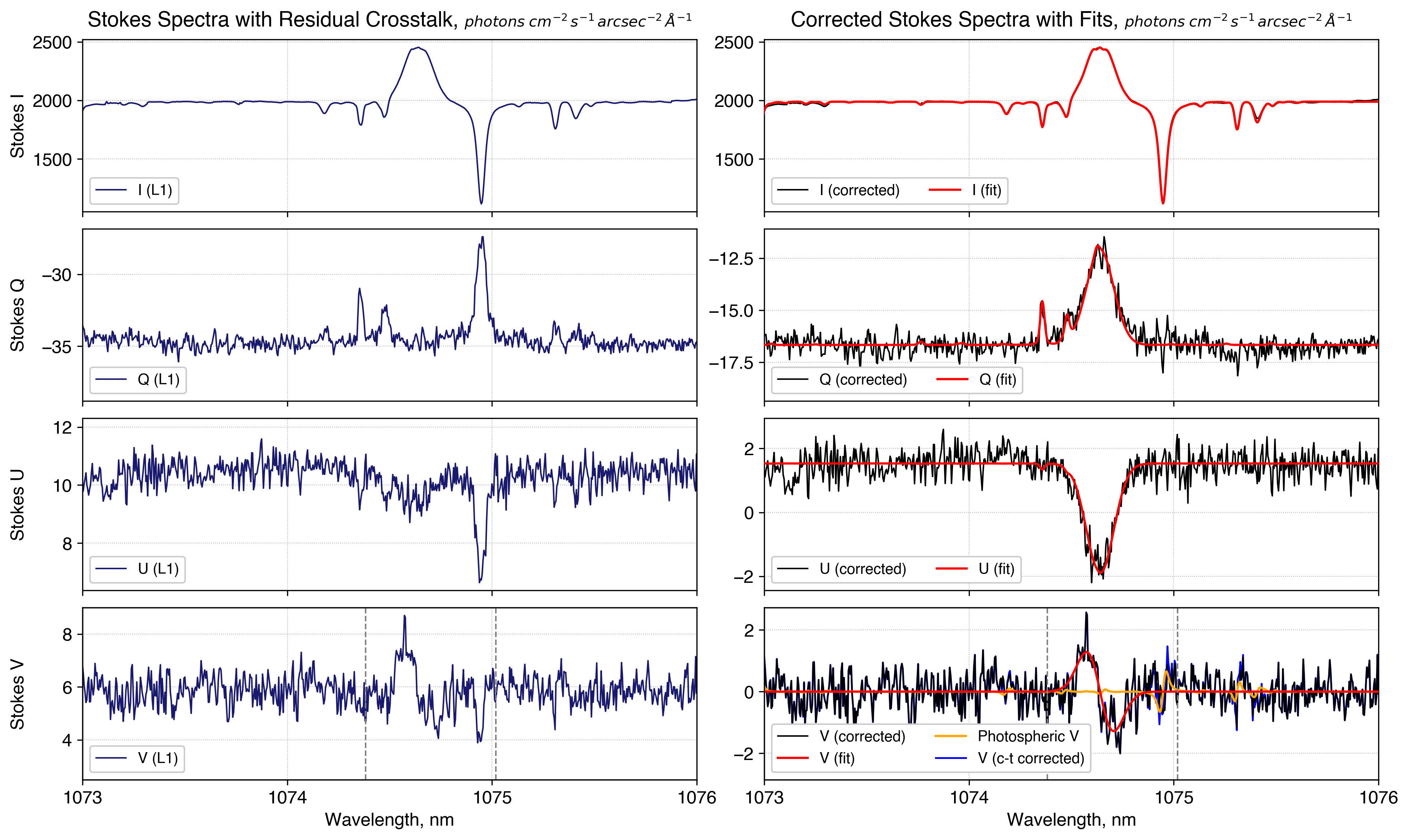}
    \caption{Stokes line profiles before (navy, left column) and after (black, right column) cross-talk correction, for the pixel highlighted by the red dashed line in Figure \ref{fig:stokes_all}. The fitted profiles are displayed in red over the corrected Stokes profiles.
    The corrected Stokes $V$ panel (bottom-right) also shows the Stokes $V$ signal from photospheric scattering (orange) and cross-talk (c-t) corrected Stokes $V$ signal before the photospheric signal is also removed (blue).
    The vertical dashed lines in the bottom row highlight the spectral window over which the profile-normalized Stokes $V$ values are calculated.}
    \label{fig:crosstalk}
\end{figure}

We present the sample spectra of an individual pixel in Figure \ref{fig:crosstalk}. This pixel contains the strongest Stokes $V$ amplitude of the spectral slice examined in Figure \ref{fig:stokes_all} (marked by the vertical red dashed line). The location of the pixel corresponds to a bright looptop source in Raster C. Figure \ref{fig:crosstalk} presents L1 Stokes spectra in the left column, alongside cross-talk corrected spectra (black) and fitted Stokes profiles (red) in the right column. This comparison demonstrates the importance of the cross-talk reduction described in Figure \ref{sec:measurements} and \citet{Schad2024}. Of particular importance is the bottom-right panel of the figure, which presents the corrected coronal Stokes $V$ signal and fitted profile. The orange line in this panel shows the scattered photospheric Stokes $V$ emission, and blue line the total cross-talk corrected Stokes $V$ spectra \textit{before} the photospheric emission is considered. This photospheric contribution is removed (to create the black curve) before the data is fitted.

Examining the fitted Stokes $V$ profile in Figure \ref{fig:crosstalk}, we find a peak signal-to-noise ratio of $2.8$, where the noise level is estimated from the standard deviation of Stokes $V$ outside the selected spectral window (outlined in Appendix B). Considering the full fitted line profile and assuming independent noise between spectral samples, we obtain a combined signal-to-noise ratio of $\approx15$. With a measured $B_{LOS}=-33.6$ G, this corresponds to an estimated statistical $1\sigma$ uncertainty of $2.2$ G and $2\sigma$ uncertainty $4.4$, assuming that the other fitted model parameters are well constrained. 
This example pixel contains the strongest Stokes $V$ signal in the (red dashed) slice presented in Figure \ref{fig:stokes_all}, although many stronger signals are observed in other slices and rasters of this dataset (as demonstrated by the looptop cross-section presented in Figure \ref{fig:extrapolation}). Examining representative pixels in the same slice, we find combined signal-to-noise ratios of $\gtrsim5$ for $B_{LOS}\approx-20$ G and $\approx2$ for $B_{LOS}\approx-10$ G. For the pixels examined, the Stokes $V$ signal becomes indistinguishable from the background noise at or below $|B_{LOS}|\approx5$ G.

\section{Definition of Profile-normalized Stokes \(V\)}
\label{sec:appendix_stokesv}

To characterize the circular polarization, we calculate for each spatial pixel a profile-normalized Stokes \(V\) coefficient, $\mathcal{V}$, with units of $photons\, cm^{-2}\, s^{-1}\, arcsec^{-2}\, \text{\textit{\AA}}$, from the median ratio of the observed Stokes \(V\) profile to the wavelength derivative of the area-normalized Stokes \(I\) profile. This is defined as:
\begin{equation}
\mathcal{V} =
\median{}_{\lambda}
\left[
\frac{V(\lambda)}
{\displaystyle \frac{d}{d\lambda}
\left(I(\lambda)/\mathcal{I}\right)}
\right],
\qquad
\mathcal{I} = \int I(\lambda)\,d\lambda,
\end{equation}
where $I(\lambda)$ is the fitted, continuum-subtracted emission profile and the median is evaluated over a selected spectral window of 1074.38-1075.02 nm for the Fe XIII 1074.7 nm line and 1079.45-1080.18 nm for the Fe XIII 1079.8 nm line. This window is visualized by the dashed gray lines in the Stokes $V$ panels of Figure \ref{fig:crosstalk}. These spectral ranges were chosen to isolate the Fe XIII lines (allowing for any reasonable Doppler shift or line broadening), ignoring the higher noise region beyond the lines. Under the weak-field Zeeman approximation,

\begin{equation}
\mathcal{V} =
-C_Z g_{\mathrm{eff}} \lambda_0^2
B_{\mathrm{LOS}} \mathcal{I},
\end{equation}

\noindent where $C_Z = 4.67\times10^{-13}$ for wavelength in Angstroms and magnetic field in gauss. The maps in the middle column of Figure \ref{fig:StokesIV} therefore represent an intensity-weighted magnetic-field diagnostic, rather than a strictly wavelength-integrated Stokes \(V\) signal. The corresponding \(B_{\rm LOS}\) maps are presented in the right column of Figure \ref{fig:StokesIV}.







\begin{acknowledgments}
No generative AI was used in the writing of this manuscript.

The research reported herein is based on data collected with the U.S. National Science Foundation (NSF) Daniel K. Inouye Solar Telescope (DKIST), built and operated by the NSF National Solar Observatory (NSO). NSO is managed by the Association of Universities for Research in Astronomy, Inc. (AURA), and funded under a cooperative agreement with the NSF. DKIST is located on land of spiritual and cultural significance to Native Hawaiian people. The use of this important site to further scientific knowledge is done so with appreciation and respect.

R.J.F. thanks support from NASA HGI award 80NSSC25K7927. M.D.K. acknowledges support from NASA ECIP NNH18ZDA001N and NSF CAREER SPVKK1RC2MZ3 awards.  The contribution of D.W.L was supported by NASA HGI award 80NSSC25K7685.
\end{acknowledgments}

\bibliographystyle{aasjournalv7.1}
\bibliography{bibliography}



\end{document}